\documentclass[aps,prab,reprint,superscriptaddress,floatfix]{revtex4-2}
\usepackage{graphicx}
\usepackage{booktabs}
\usepackage{amsmath}
\usepackage{siunitx}
\usepackage{tikz}
\usepackage{hyperref}

\definecolor{lime}{HTML}{A6CE39}
\DeclareRobustCommand{\orcidicon}{%
  \begin{tikzpicture}
  \draw[lime, fill=lime] (0,0)
    circle [radius=0.16]
    node[white] {{\fontfamily{qag}\selectfont \tiny ID}};
  \draw[white, fill=white] (-0.0625,0.095)
    circle [radius=0.007];
  \end{tikzpicture}%
  \hspace{-2mm}%
}
\foreach \x in {A, ..., Z}{%
  \expandafter\xdef\csname orcid\x\endcsname{%
    \noexpand\href{https://orcid.org/\csname orcidauthor\x\endcsname}{\noexpand\orcidicon}}%
}

\begin{document}

\title{Binary Activation of Knobs for Accelerator Lattice Design}
\author{Yongjun Li\,\orcidA}
\email{yli@bnl.gov}
\affiliation{Brookhaven National Laboratory, Upton, New York 11973, USA}
\author{Timur Shaftan}
\affiliation{Brookhaven National Laboratory, Upton, New York 11973, USA}

\begin{abstract}
A central question in modern accelerator design is how many magnet
knobs are needed, where to place them, and how to set their strengths
to meet performance targets under prescribed constraints. We address
this question with a binary-activation method in which an activation
bit determines whether each knob's continuous strength is applied.
Starting from a deliberately redundant set of candidate knobs at
physically available locations, the optimizer varies the activation
bits and strengths jointly. It minimizes the number of active knobs
alongside the beam-dynamics objectives to identify configurations
that meet the desired performance targets with the fewest active
knobs. Two storage-ring case studies demonstrate sextupole knob reduction
at NSLS-II and octupole location selection in a ring with a hybrid
multibend achromat lattice.
\end{abstract}

\maketitle

Accelerator lattice optimization commonly fixes the magnet layout
before varying the strengths of selected tuning knobs. In storage
rings, for example, sextupole and octupole knobs are placed at
prescribed locations for chromaticity correction and dynamic-aperture
(DA) optimization. In beam transport lines, quadrupole and sextupole
knobs may be placed at candidate locations to match Twiss parameters
and dispersion to downstream accelerators or to provide bunch
compression in a free-electron laser.

A fixed layout leaves open \emph{how many} independently powered
knobs are needed and \emph{where} they should be placed. Too few
knobs can limit performance, while unnecessary knobs require
additional power supplies and increase commissioning effort,
calibration burden, and operating costs. Because the required number
and locations are rarely known in advance, evaluating multiple fixed
layouts by trial and error can be inefficient.

Previous work at the National Synchrotron Light Source II (NSLS-II)
showed that using a chaos indicator as the sole optimization objective
could identify an alternative sextupole configuration that preserved
performance with one fewer knob \cite{li2026sextupole}. 
Such physics-guided approaches provide
important insight into nonlinear optimization, however, they still require the candidate
knob locations to be specified in advance and do not automatically optimize the
number and locations of independently powered families.

We address this problem by making the selection of active knob
locations part of the optimization. The search starts from a
deliberately redundant set of candidate knobs at physically available
locations. Each candidate knob has a binary activation bit and a
continuous strength, which a multiobjective genetic algorithm evolves
jointly. The resulting Pareto front shows the trade-off between lattice
performance and the number of active knobs, allowing the designer to
choose the number, locations, and strengths of the knobs that best meet
the design objectives.

The method is intended for early-stage lattice design, when candidate
knob locations and correction schemes are still being defined. It can
also be used to assess whether an existing lattice can meet its
performance requirements with fewer knobs. It applies to both linear
and nonlinear optics design in single-pass transport systems and
storage rings. The examples in this Letter focus on storage-ring DA
optimization with sextupole and octupole knobs.

Let the lattice contain $N$ candidate knobs, where a knob represents
a group of magnets powered in series. Knob $i$ is described by two genes in genetic algorithm,
\begin{equation}
 z_i\in\{0,1\},\qquad K_i\in[K_i^{\min},K_i^{\max}],
\end{equation}
where $K_i$ is the setting appropriate to the element type, for example,
$K_1$ for quadrupoles, $K_2$ for sextupoles, or $K_3$ for octupoles. The
activation part of the genome is therefore the $N$-bit vector
$\mathbf{z}=(z_1,\ldots,z_N)$, which directly represents one of the $2^N$
possible subsets of candidate locations. The setting applied in the lattice
evaluation is
\begin{equation}
 K_i^{\mathrm{eff}}=z_iK_i ,
\end{equation}
so a deactivated knob is exactly off rather than merely weak. The activation
gene determines whether a candidate location is retained, while the continuous
gene supplies its setting only when that location is active. This explicit
gating is more reliable than allowing redundant strengths to converge toward
zero: continuous optimization can reduce a strength, but the activation bit
removes the associated knob exactly when it is inactive.

\begin{figure}[!ht]
\centering
\includegraphics[width=\columnwidth]{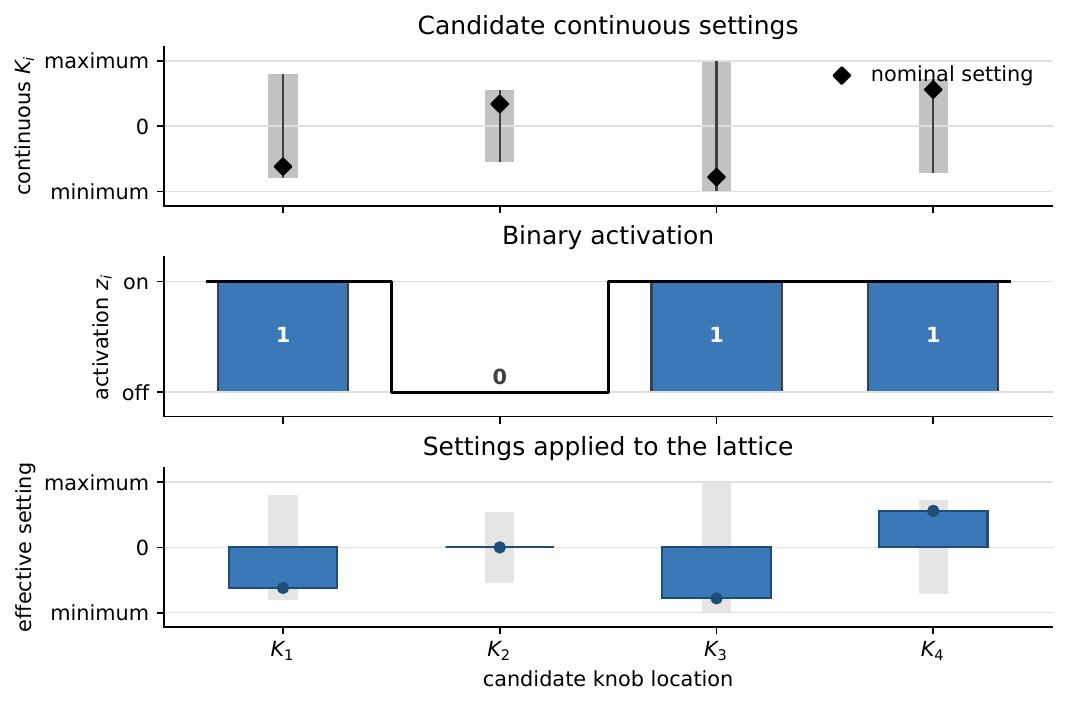}
\caption{Binary activation of four candidate knobs. The upper row
shows the allowed strength range and nominal setting for each knob.
The middle row shows the activation bits $z_i\in\{0,1\}$, and the
lower row shows the effective strengths applied to the lattice.
The second knob is inactive, so its effective strength is zero.}
\label{fig:activation}
\end{figure}

With this activation gating, we can start from a deliberately redundant configuration, allocating more than needed knobs at physically available locations, then allow the optimizer to select optimal number, locations and strength of knobs.  
The number of active knobs,
\begin{equation}
 N_{\mathrm{active}}=\sum_{i=1}^{N}z_i ,
\end{equation}
is minimized alongside the performance objectives. The optimizer therefore
searches for the simplest correction scheme to reach desired
performance, rather than treating sparsity as post-processing.
The method thereby addresses the location and
count questions with the same machinery.  Figure~\ref{fig:activation}
summarizes the coupling between the binary and continuous portions of the
genome.

In a physics-informed optimization, selected knobs can be required to
remain active, such as chromatic sextupoles at locations already
identified as optimal. Their activation bits are fixed at one, while
their strengths remain continuous optimization variables.

For storage or reporting, the activation pattern can alternatively be encoded
as a single integer $a\in\{0,\ldots,2^N-1\}$, whose $N$-bit binary
representation is $\mathbf{z}$. Before crossover and mutation, the
integer needs to be decoded into its component bits so that flipping one bit
activates or deactivates exactly one candidate knob.

We use NSGA-II \cite{deb2002} with a fixed-length genome containing
binary activation bits and continuous strengths. For each knob,
uniform crossover independently inherits $z_i$ from one parent,
while blend crossover forms $K_i$ as a bounded convex combination
of the two parental strengths. Bit-flip mutation changes $z_i$,
and bounded Gaussian mutation perturbs $K_i$. The mutation
probabilities are 0.08 for the activation bit and 0.25 for the
continuous strength, per knob.

The crossover and mutation operators act on the continuous strength
genes of both active and inactive knobs. When $z_i=0$, the lattice
evaluation uses $K_i^{\mathrm{eff}}=0$ and is independent of the stored
value of $K_i$. Retaining this value keeps the genome length fixed
and provides a strength for immediate use if the knob is activated.

In some situations, a minimum number of active families can be specified
\emph{a priori} to ensure that the search considers only configurations with
sufficient control freedom. After variation, the activation vector is repaired
when necessary to satisfy this prescribed minimum count.

We denote the lattice performance metrics to be maximized by $F_j$
and/or those to be minimized by $G_j$. The objectives are
\begin{equation}
  \begin{aligned}
    &\max F_1,\ldots,\max F_m,\qquad \min G_1,\ldots,\min G_n,\\
    &\min N_{\mathrm{active}}.
  \end{aligned}
\end{equation}
The $F_j$ may include DA and Local Momentum Aperture (LMA), while the $G_j$
may include chaos indicators such as tune diffusion estimated by
frequency-map analysis \cite{laskar1993}.

Nondominated sorting and crowding distance retain solutions with
different trade-offs between lattice performance and knob count.
Hard constraints are handled by feasibility-first dominance. A configuration is feasible if it satisfies the prescribed constraints, such as a lower bound on linear chromaticity. Every
feasible individual dominates every infeasible individual, and among
infeasible individuals, the one with the smaller constraint violation
is preferred. For example, a lower bound on linear chromaticity can
be checked before DA tracking, avoiding costly tracking evaluations
for configurations that fail this requirement. Configurations with
unstable off-momentum optics or a failed closed-orbit search receive
a score of zero and are rejected during selection.

We demonstrate the method by optimizing the DA of two storage rings,
a third-generation double-bend achromat and a fourth-generation hybrid
multibend achromat, using sextupole and octupole knobs as applicable.
We evaluate the DA on grids in the on-momentum $(x,y)$ plane and the
$(x,\delta_p)$ plane, where $\delta_p=\Delta P/P$. The launch
coordinates are referenced to the closed orbit at the corresponding
momentum offset. We perform element-by-element symplectic tracking
\cite{yoshida1990} with fixed integration slicing in TrackPad.jl
\cite{trackpad} and cross-check selected results with
\textsc{elegant} \cite{borland2000}.

In both storage-ring case studies, we maximize the on- and off-momentum
DA scores and minimize the number of active knobs. The Pareto front
shows the trade-off between nonlinear performance and knob count. 
We represent each DA map as a Boolean survival grid over the
common scan window and use four-neighbor flood fills to distinguish
the aperture connected to the origin from holes and detached
survivor islands. We denote the number of surviving cells in the component connected to
the origin by $N_{\mathrm{core}}$, the number of lost cells enclosed
by the survivor region by $A_{\mathrm{hole}}$, and the number of
surviving cells outside the connected core by $N_{\mathrm{disc}}$.
The DA score for each plane is
\begin{equation}
  S_{\mathrm{DA}}=N_{\mathrm{core}}
    -2A_{\mathrm{hole}}-N_{\mathrm{disc}}.
  \label{eq:score}
\end{equation}
The score favors a large connected aperture and penalizes holes and
fragmentation even when the total survivor count is high. We assign
each enclosed lost cell a penalty of two on the survivor-count scale.

\begin{figure}[!t]
\centering
\includegraphics[width=0.95\columnwidth]{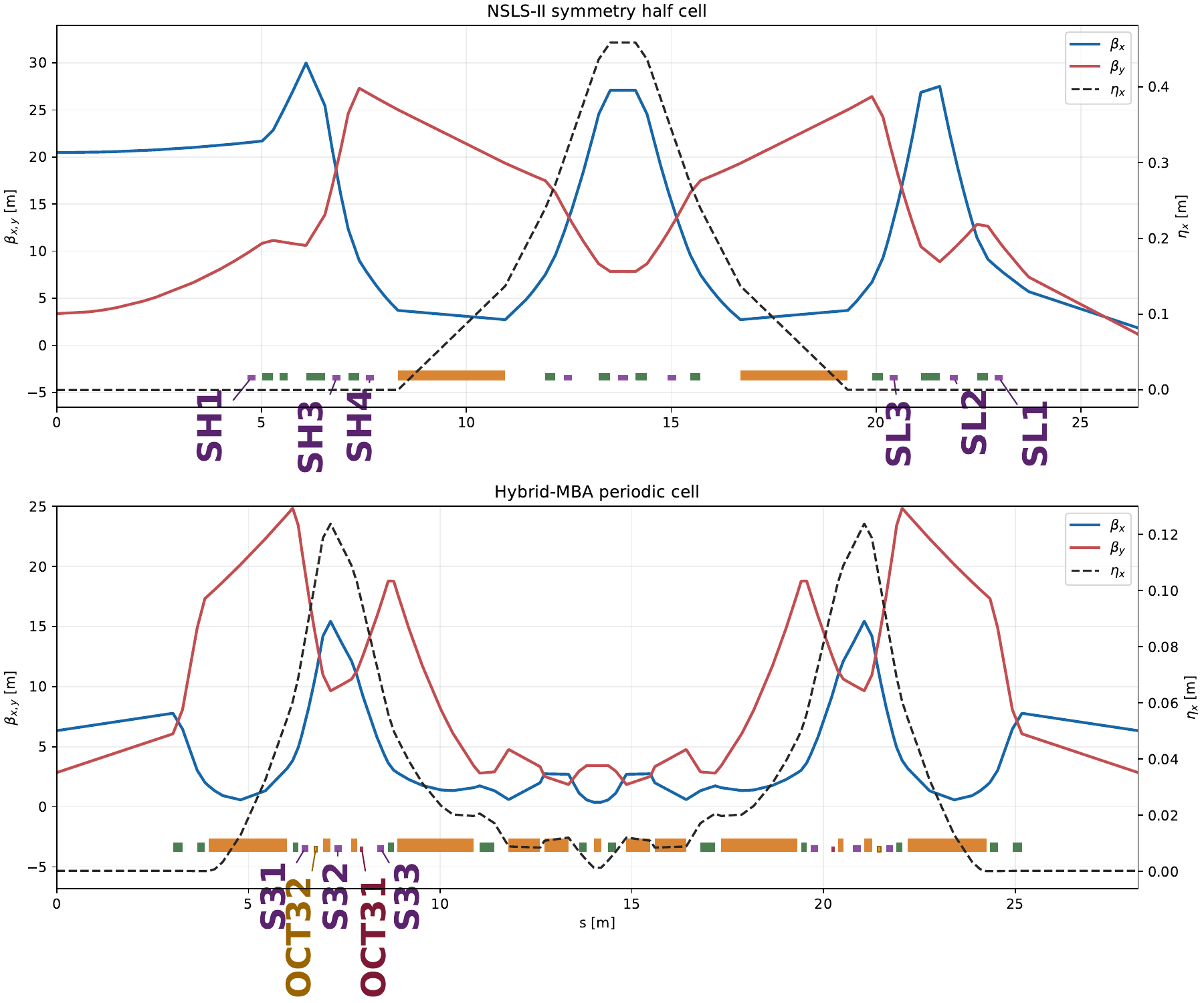}
\caption{Optics and nonlinear-magnet layouts for the two case studies. Top:
one symmetry half of the NSLS-II cell, with the harmonic-sextupole candidate
families labeled. Bottom: a full hybrid-MBA periodic cell, with S31--S33, OCT31,
and the gold OCT32 candidate location labeled.}
\label{fig:case-optics}
\end{figure}

The first study revisits the NSLS-II lattice. The upper panel of
Fig.~\ref{fig:case-optics} shows the six candidate harmonic sextupole
knobs (SH1, SH3, SH4, SL1, SL2, and SL3), each controlling a symmetric
pair in the cell. These knobs compensate for the nonlinear effects of
the chromatic sextupoles and enlarge the DA. Their strengths are
bounded by $K_2\in[-40,40]~\si{m^{-3}}$.

An initial binary-activation search found no configuration with fewer
than four active knobs that achieved performance comparable to the
nominal design. We therefore imposed a minimum of four active knobs
through activation-vector repair. Under this constraint, all four-knob
solutions on the final Pareto front select the same activation pattern,
with SH1, SH4, SL2, and SL3 active and SH3 and SL1 inactive.

\begin{figure}[!t]
\centering
\includegraphics[width=0.95\columnwidth]{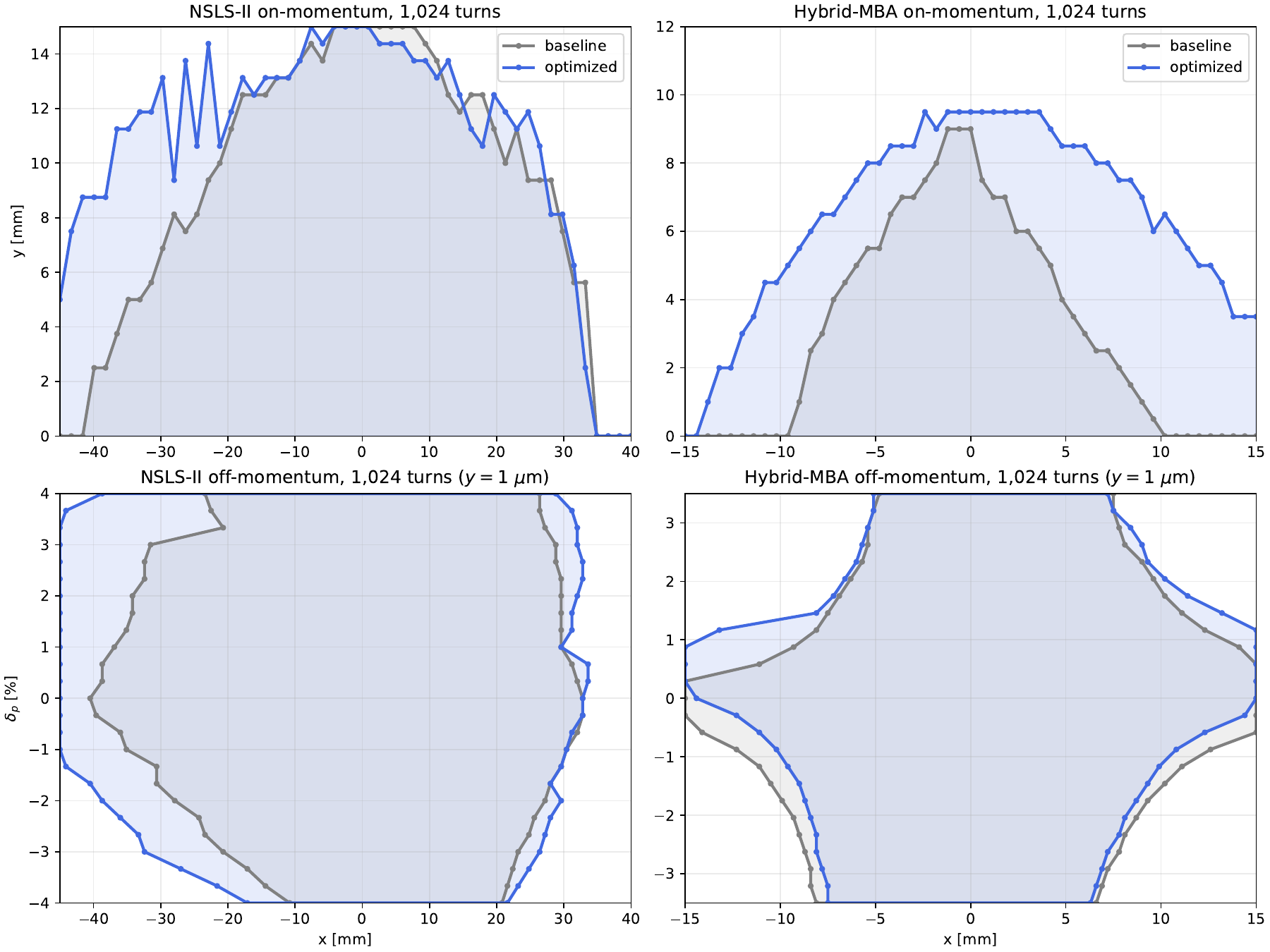}
\caption{DA boundaries from 1,024-turn \textsc{elegant} tracking
for the nominal designs (gray) and selected optimized solutions
(blue). The left column shows results for NSLS-II, and the right column
shows results for the hybrid-MBA ring. The top row shows the on-momentum $x$--$y$ aperture,
and the bottom row shows the off-momentum $x$--$\delta_p$ aperture
at $y=\SI{1}{\micro m}$.}
\label{fig:case-da}
\end{figure}

The left column of Fig.~\ref{fig:case-da} compares the 1,024-turn DA boundaries
of the nominal design and the selected solution. The selected solution
improves both DA scores while reducing the number of active harmonic
sextupole knobs from six to four. The applied strengths are
$K_2=(20.239,0,-24.863,0,24.847,-22.507)~\si{m^{-3}}$
in the order (SH1, SH3, SH4, SL1, SL2, SL3).

The second case study examines octupole knob selection for DA
optimization in a diffraction-limited storage ring with a hybrid
multibend achromat (hybrid-MBA) lattice. The model consists of 28
repetitions of the standard cell shown in the lower panel of
Fig.~\ref{fig:case-optics}.

The candidate set comprises three sextupole knobs (S31, S32, and S33)
and two octupole knobs (OCT31 and OCT32). Each knob controls a
symmetric pair of locations within the dispersion bumps. In the
baseline design, OCT31 is the sole active octupole knob, with a
strength of $K_3=-9{,}000~\si{m^{-4}}$. We test whether both octupole
knobs are needed and, if one suffices, which placement yields the
larger DA.

During the optimization, the three sextupole knobs remain active to correct the linear
chromaticities, with strengths bounded by
$K_2\in[-150,150]~\si{m^{-3}}$. The two octupole knobs carry activation
bits, and their strengths are bounded by
$K_3\in[-12{,}000,12{,}000]~\si{m^{-4}}$. The optimizer varies the
octupole activation bits and strengths jointly with the sextupole
strengths. Feasibility requires $\xi_x,\xi_y\geq 0.02$ per cell,
corresponding to a lower bound of 0.56 in each plane for the full
28-cell ring.

The right column of Fig.~\ref{fig:case-da} compares the baseline
design with the selected solution. The joint sextupole--octupole
optimization deactivates OCT31 and activates OCT32, retaining one
active octupole knob. The selected OCT32 strength,
$K_3=-2{,}977~\si{m^{-4}}$, is about one-third the magnitude of the
baseline OCT31 strength. The jointly optimized configuration
approximately doubles the on-momentum DA area while preserving the
off-momentum aperture area.

Binary activation turns the number and locations of tuning knobs into
optimization variables, allowing a deliberately redundant candidate set to be
pruned according to the design objectives. The activation bits are genuine
optimization variables---initialized, crossed over, mutated, and selected
jointly with the strengths---rather than a random post-processing step. A
physics-informed repair operator, or fixed-on bits, prevents the sparsity
objective from collapsing the search onto physically uninteresting near-empty
configurations, while feasibility-first dominance keeps hard requirements, such
as chromaticity bounds, outside the objective trade-off.

The case studies use ideal, error-free lattices to demonstrate the
method. For operational applications, the framework can incorporate
tune constraints, physical apertures, insertion devices, magnet errors,
and correction schemes, with robustness assessed across multiple error
seeds. Beyond the DA scores used here, binary activation can be combined
with other design objectives, including beam
lifetime~\cite{borland2010lifetime}, local momentum aperture, and fast
chaos indicators~\cite{montanari2025chaos}. Neural-network
surrogates~\cite{wan2020nn,edelen2020} and foundation models could
accelerate beam-dynamics evaluations and make it practical to explore
larger sets of candidate knobs.

\noindent\textbf{Data availability statement.} No publicly available research
data or software support this manuscript. Requests for further information or
data may be directed to the author.

\noindent\textbf{AI usage disclosure.} During manuscript preparation and
coding, the author used ChatGPT 5.6 Terra and 6.2 Sol to assist with revising explanatory
text. The authors independently reviewed, edited, and verified all resulting
text and scientific claims and take full responsibility for the manuscript.

\begin{acknowledgments}
We thank Christopher Mclauchlin, Victor Smaluk, Junha Kim, Moses
Chung, Jaehyun Kim, and Minghao Song for helpful discussions.
This work was supported by Brookhaven Science Associates, LLC, under
Contract No.~DE-SC0012704 with the U.S. Department of Energy (DOE).
Y.L. acknowledges additional support from the DOE Office of Basic
Energy Sciences through Field Work Proposal 2025-BNL-PS040.
\end{acknowledgments}

\bibliography{binary_activation}
\end{document}